\documentclass[journal]{IEEEtran}
\usepackage{cite}
\usepackage{amsmath,amssymb,amsfonts}
\usepackage{graphicx}
\usepackage{textcomp}
\usepackage{array}
\usepackage{dsfont}   
\usepackage{placeins} 
\usepackage{stfloats} 
\usepackage{flafter}  
\usepackage[utf8]{inputenc}
\usepackage{newunicodechar}
\newunicodechar{−}{\ensuremath{-}}
\newunicodechar{→}{\ensuremath{\rightarrow}}
\newunicodechar{×}{\ensuremath{\times}}
\usepackage{orcidlink} 
\hypersetup{hidelinks} 

\begin{document}

\title{Adaptive Extraction Window Length for Quantum Random Number Generators under Non-Stationary Min-Entropy}
\author{Ki-soon~Yu\textsuperscript{*}\,\orcidlink{0009-0006-6217-2037}, Chang~Nyoung~Song, and Minseop~Choi%
\thanks{This work has been submitted to the IEEE for possible publication. Copyright may be transferred without notice, after which this version may no longer be accessible.}%
\thanks{The authors are with NORMA, Inc., Seoul, Republic of Korea (e-mail: ks\_yu@norma.co.kr; ssongnim@norma.co.kr; minsubb13@norma.co.kr).}%
\thanks{\textsuperscript{*}Corresponding author: Ki-soon Yu (e-mail: ks\_yu@norma.co.kr).}}

\maketitle

\begin{abstract}
In a quantum random number generator, a fixed-window method keeps the observation and extraction window sizes constant even when the entropy source’s statistical properties change.
If the source’s min-entropy per bit decreases, the observation-window estimate can exceed the true value for the current extraction window, potentially leading to an excessive output length.
This study aims to increase the total number of output bits while suppressing excessive output lengths.
To this end, we compute a between-block heterogeneity index from blocks preceding the current extraction window by comparing differences among their min-entropy estimates with estimation error.
Based on this index, we propose a window-switching method that selects the next observation and extraction window sizes, and an output-length correction term that adjusts the current extraction window’s output length.
We compare the proposed and fixed-window methods using eight types of simulated data in which the source’s statistical properties remain constant or vary over time.
The evaluation metrics are the total output length over accepted windows and the fraction of windows flagged for over-extraction.
For all eight types, the proposed method’s total accepted output exceeded that of the fixed-window method by 7.2\% to 12.1\%, but its fraction of flagged windows was higher for two.
When we compared the same extraction windows before and after applying the proposed method’s correction term, the largest absolute percentage change in the total accepted output across types was approximately 1.1\%, and the total number of windows flagged for over-extraction decreased from 282 to 130.
\end{abstract}


\section{Introduction}
\label{sec:intro}

The distribution of raw bit strings from a physical entropy source is generally nonuniform, so the strings are post-processed with a randomness extractor to obtain uniform random bits \cite{b1}, \cite{b2}, \cite{b3}.
Passing statistical tests alone does not guarantee that the output of a random number generator is unpredictable \cite{b4}, \cite{b5}, \cite{b6}.
The min-entropy of the raw bits determines how many random bits can be extracted \cite{b7}, \cite{b8}, so min-entropy is estimated and the resulting estimate is used to set the output length \cite{b8}.

Factors such as temperature, supply voltage, and component aging can change the statistical properties of an entropy source during operation \cite{b9}, \cite{b10}, \cite{b11}, \cite{b12}.
When the source changes, fixing the output length in advance can leave some of the min-entropy of the raw bits unused or result in an excessive output length \cite{b13}.
Responding to such changes requires estimating min-entropy during operation and adjusting the output length according to that estimate \cite{b13}.
However, overestimating min-entropy can result in an excessive output length.
Indeed, a study of data with time-varying distributions reported that prediction-based estimators tended to overestimate min-entropy \cite{b14}.
Therefore, when the source changes, increasing the total number of output bits and suppressing excessive output lengths must be considered together.

Choe and Xavier \cite{b13} analyze an architecture that sets the output length using min-entropy estimates obtained during operation.
In their simulations, they fix both the size of the window used for estimation and the number of raw bits supplied to the extractor.
Other studies use entropy assessments to adjust either the number of raw bits supplied to the extractor or the extraction ratio \cite{b10}, \cite{b15}, \cite{b16}.

For a learning system trained on changing data, a short window allows rapid adaptation to changes, but an excessively short window impairs performance during stable periods.
A long window, by contrast, supports good performance during stable periods but slows the response to changes \cite{b17}.
Researchers note a similar trade-off when a prediction-based min-entropy estimator is retrained using only a fixed number of the most recent samples.
A large window makes the estimator less sensitive to changes in the distribution, whereas a small window limits the number of samples available for training \cite{b14}.
Taken together, these studies address how entropy assessments guide adjustments to the extraction process and how window size affects learning when the data change.

In this study, we aim to suppress excessive output lengths while increasing the total number of output bits.
To achieve this aim, we adjust both the output length and the sizes of the windows used for estimation and extraction as the source changes.
Our contributions are as follows.
First, we propose a window-switching method that responds to changes in the source by selecting the sizes of the observation window used to estimate min-entropy and the extraction window used to extract random bits.
The method assesses between-block heterogeneity by comparing differences among blockwise min-entropy estimates with estimation error and then uses this assessment to select the sizes of the next observation and extraction windows.
Second, we propose an output-length correction term that decreases or increases the output length of the current extraction window according to the degree of between-block heterogeneity.

In the evaluation, we use the data-generating model to calculate a lower bound on the allowed output length for each extraction window in the simulated data.
We flag a window for over-extraction if its calculated output length exceeds that bound.
We obtain the total output length over accepted windows by summing the calculated output lengths that do not exceed the lower bounds for their respective windows.
We evaluate this total alongside the fraction of windows flagged for over-extraction.
The evaluation includes data generated under conditions not used for parameter selection and data that do not satisfy the estimator’s assumptions.

This paper is organized as follows.
Section~\ref{sec:related} reviews related work, and Section~\ref{sec:proposed} describes the window-switching method and the output-length correction term.
Section~\ref{sec:experiments} presents the results of the performance evaluation on simulated data, and Section~\ref{sec:conclusion} concludes the paper.

\section{Related Work}
\label{sec:related}

This section reviews studies that set the output length from min-entropy estimates and studies that detect changes in the source.

\subsection{Studies on Setting the Output Length from Estimates}
\label{sec:II-A}

Choe and Xavier \cite{b13} analyze an architecture that divides raw bits into blocks and sets the output length according to the min-entropy estimate obtained for each block.
In this architecture, an estimate that exceeds the true min-entropy can lead to an excessive output length.
To analyze how far the output distribution can deviate from the uniform distribution, the authors assume that the probability of overestimating the min-entropy of any given block does not exceed a specified upper bound.
They also assume that a block whose estimate does not exceed the true value retains at least the estimated min-entropy even after conditioning on public information.
Under these two assumptions, they prove that the statistical distance between the output distribution and the uniform distribution is at most the sum of the upper bound on the probability of overestimation and the extractor error.
In their simulations, they keep both the block size and the size of the window used for estimation fixed.

Other studies estimate min-entropy online in physical quantum random number generators (QRNGs) and use the resulting estimates to set the output length \cite{b18}, \cite{b19}.
In this study, we build on the architecture of Choe and Xavier \cite{b13} by switching the sizes of the windows used for estimation and extraction as the source changes and adjusting the output length based on differences among blockwise estimates.

\subsection{Studies on Adjusting Random Bit Generation in Response to Monitoring Results}
\label{sec:II-B}

Guo et al.\ \cite{b15} propose an architecture that monitors a QRNG’s entropy source during operation and adjusts the extraction ratio when an anomaly is detected, without interrupting random bit generation.
To detect anomalies, they use the Kullback–Leibler divergence to quantify the difference between the distribution obtained by measuring the source’s quantum state and the theoretical distribution for the vacuum state.
They set a threshold using statistics collected during prolonged stable operation and declare an anomaly when the calculated divergence reaches that threshold.
When an anomaly is declared, the system recalculates the quantum conditioned min-entropy and changes the hash input length to adjust the extraction ratio.
The hash output length and the number of measurements used to detect an anomaly remain fixed.
The authors note, however, that the system cannot monitor the source while it determines the distribution and computes the Kullback–Leibler divergence.

Other studies use monitoring results to determine how many times raw bits are accumulated using exclusive OR (XOR) \cite{b20}, how long an oscillator runs for observation \cite{b21}, or whether an entropy source is isolated and at what rate the generator produces output \cite{b22}.
None of these three studies varies the extractor’s output length based on a min-entropy estimate.

\subsection{Studies on Detecting Changes in the Mean and Adjusting Window Size}
\label{sec:II-C}

Methods for detecting a change in the mean of sequential observations include adaptive windowing (ADWIN) \cite{b23}, the cumulative sum (CUSUM) test \cite{b24}, and the Page–Hinkley test \cite{b17}, \cite{b25}.
In this study, we use ADWIN and the Page–Hinkley test for performance comparisons.

ADWIN \cite{b23} collects recent observations in a window, splits the window into an earlier and a later segment, and compares their means.
If the absolute difference between the two means exceeds a threshold for at least one split, ADWIN detects a change and shrinks the window by removing the oldest observations first.
Thus, the window grows when no change is detected and shrinks when a change is detected.

The Page–Hinkley test \cite{b17}, \cite{b25} is a variant of the CUSUM test \cite{b24}.
To detect an increase in the mean, the test subtracts the cumulative mean and a tolerance from each observation and accumulates the resulting differences.
It signals a change when the difference between the cumulative sum of these differences and its minimum to date exceeds a threshold.

ADWIN adjusts the window size, while the CUSUM and Page–Hinkley tests raise alarms to signal changes.
None of the three methods addresses how to set the output length.

\subsection{Studies on Applying Change Detection to Min-Entropy Estimation}
\label{sec:II-D}

Zhu et al.\ \cite{b14} propose a method for estimating the min-entropy of data whose distribution changes over time.
The method uses ADWIN2 \cite{b23}, a more computationally efficient version of ADWIN, to locate change points in the distribution and divides the data into segments at those points.
A neural network predicts the next value using raw samples and the statistical features of each segment, and the method estimates min-entropy from the accuracy of those predictions.
The authors note, however, that their method does not apply to all data with changing distributions and requires more computation than the estimators in SP 800-90B.

Han et al.\ \cite{b26} propose a method that detects a decline in a neural network’s predictive performance and adjusts the learning rate in response.
Their method was designed to estimate min-entropy after data collection.
Both studies focus on min-entropy estimation and do not address how to use the resulting estimate to set the output length of the extractor.

\section{Proposed Method}
\label{sec:proposed}

This section introduces the window-switching method and the output-length correction term, both of which use the between-block heterogeneity index. The window-switching method selects the sizes of the next observation and extraction windows, whereas the correction term decreases or increases the output length of the current extraction window.
We use the observation window to estimate the min-entropy per bit needed to set the output length, and we use the extraction window to extract random bits from the raw bits.
Using raw blocks observed before the current extraction window, we compute the heterogeneity index by comparing differences among their estimates of min-entropy per bit with the standard error of each estimate.

\subsection{QRNG Architecture and Output-Length Formula}
\label{sec:III-A}

\begin{figure}[!t]
\centering
\includegraphics[width=\columnwidth]{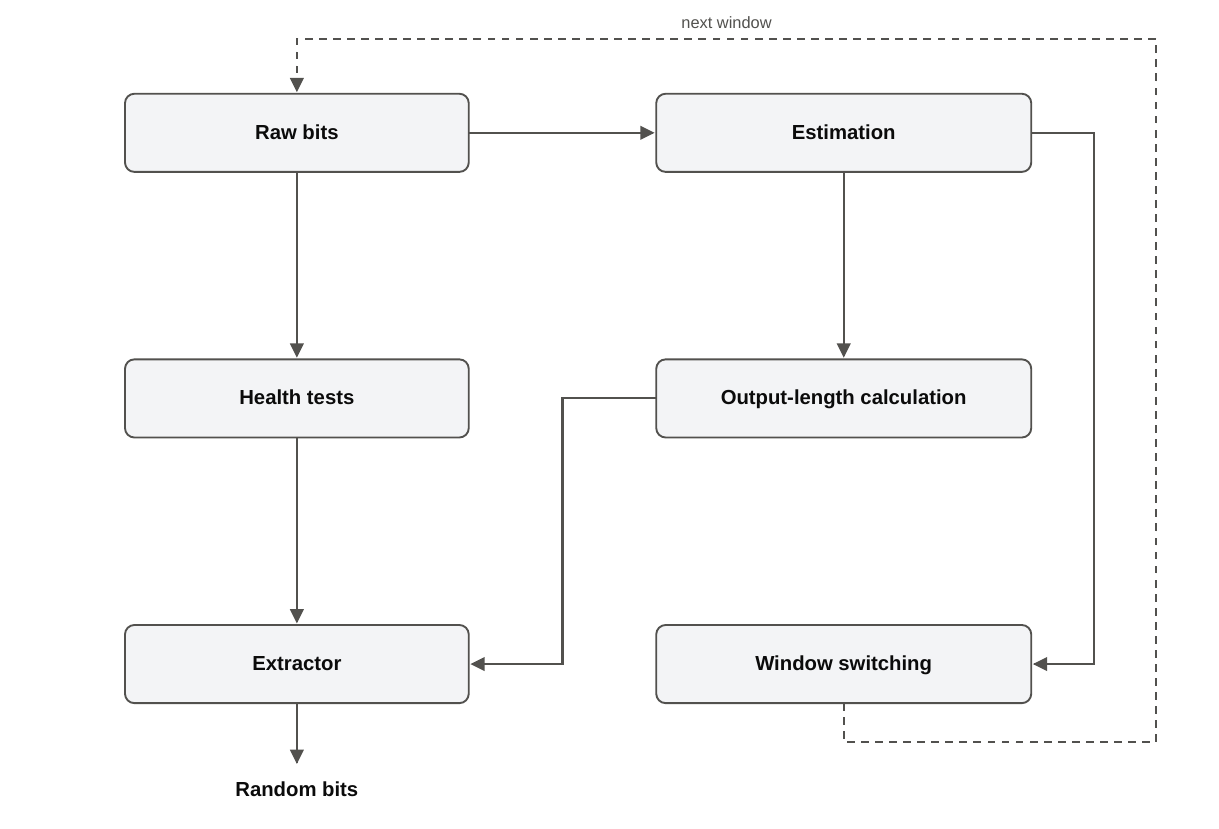}
\caption{QRNG architecture using the proposed method}
\label{fig:structure}
\end{figure}

Fig.~\ref{fig:structure} shows the architecture of a QRNG that uses the proposed method.
We first divide the raw bit string into blocks of $B$ bits.
The health test module applies the Repetition Count Test (RCT) and the Adaptive Proportion Test (APT), both based on NIST SP 800-90B \cite{b27}, to each block and sends only the blocks that pass both tests to the extractor.
Each extraction window consists of $E$ passed blocks and therefore contains $n=E\cdot B$ raw bits.

The observation window consists of the $W$ raw blocks preceding the first block $f$ of the extraction window and spans $[f-W,f)$.
Unlike the extraction window, the observation window includes blocks that failed at least one health test.
If fewer than $W$ preceding blocks are available near the beginning of a file, we use all of them.

The first extraction window starts at the first passed block with enough preceding raw blocks to fill the first observation window.
Each subsequent extraction window starts at the first passed block after the last block of the preceding extraction window.
If fewer than $E$ passed blocks remain at the end of a file, we exclude that window.

The estimation module computes the min-entropy estimate and its standard error for the observation window and separately computes the between-block heterogeneity index from the raw blocks preceding the current extraction window.
The index measures how much the blockwise min-entropy estimates differ relative to estimation error.
The output-length calculation module then computes the correction term from the heterogeneity index and uses that term together with the observation window’s min-entropy estimate and standard error to set the output length of the current extraction window.
The window-switching module compares the heterogeneity index with the switching threshold to select the sizes of the next observation and extraction windows.
Finally, the extractor takes the raw bits in the extraction window as input and outputs a random bit string of the specified length.

\subsubsection{Min-Entropy Estimation}

The proposed method uses a first-order Markov estimator to obtain an estimate of min-entropy per bit and its standard error for each block.
To calculate the output length, we use these blockwise values to obtain the observation window’s min-entropy estimate and its standard error. We also compute the between-block heterogeneity index from the same blockwise values.

We estimate the transition probabilities by counting transitions in the $B-1$ adjacent bit pairs in each block \cite{b27}.
We denote the number of transitions from bit value $x$ to bit value $y$ by $n_{xy}$ and the total number of transitions starting from $x$ by $N_x$.
\begin{equation}
\hat p_{xy}=\frac{n_{xy}}{N_x},\qquad
N_0=n_{00}+n_{01},\quad N_1=n_{10}+n_{11}
\label{eq:1}
\end{equation}
If $N_0=0$ or $N_1=0$, the transition probabilities from the corresponding bit value cannot be estimated, so we classify the block as non-estimable.

Using the transition probabilities estimated for block $b$, we obtain the per-bit probability $\hat\gamma$ of the most likely path in a long bit string. We then use $\hat\gamma$ to compute the estimate $\hat h_b$ of the model’s min-entropy per bit, also called the min-entropy rate.
\begin{equation}
\hat h_b=-\log_2\hat\gamma,\qquad
\hat\gamma=\max\left(\hat p_{00},\ \hat p_{11},\ \sqrt{\hat p_{01}\hat p_{10}}\right)
\label{eq:2}
\end{equation}
We apply the delta method to the estimated transition probabilities to approximate the standard error $se_b$ of the blockwise min-entropy estimate $\hat h_b$.
The formula for the standard error takes one of the following three forms, depending on which term determines $\hat\gamma$.
\begin{equation}
se_b=
\begin{cases}
\dfrac{1}{\ln 2}\sqrt{\dfrac{\hat p_{01}}{N_0\hat p_{00}}}, & \hat\gamma=\hat p_{00}\\[3mm]
\dfrac{1}{\ln 2}\sqrt{\dfrac{\hat p_{10}}{N_1\hat p_{11}}}, & \hat\gamma=\hat p_{11}\\[3mm]
\dfrac{1}{2\ln 2}\sqrt{\dfrac{\hat p_{00}}{N_0\hat p_{01}}+\dfrac{\hat p_{11}}{N_1\hat p_{10}}}, & \hat\gamma=\sqrt{\hat p_{01}\hat p_{10}}
\end{cases}
\label{eq:3}
\end{equation}
We average the blockwise estimates to obtain the observation window’s min-entropy estimate $\hat H_W$ and combine the blockwise standard errors to obtain its standard error $SE_W$.
\begin{equation}
\hat H_W=\frac{1}{W}\sum_b\hat h_b,\qquad
SE_W=\frac{1}{W}\sqrt{\sum_b se_b^2}
\label{eq:4}
\end{equation}
If the observation window contains fewer than $W$ blocks, we replace $W$ in the denominator of each formula with the number of blocks actually used.

The blockwise standard error $se_b$ measures the uncertainty in the block’s min-entropy estimate $\hat h_b$, and the standard error $SE_W$ for the observation window measures the uncertainty in the window’s mean estimate $\hat H_W$.
All else being equal, a larger $SE_W$ increases the margin subtracted from the observation-window estimate, so the output length decreases or remains unchanged.

If the observation window contains even one non-estimable block, the output length cannot be calculated, so the current extraction window is skipped and no random bits are output.

\subsubsection{Output Length}

For a given extractor error, the true min-entropy of the extraction window determines the limit on the output length.
Under the assumptions of the leftover hash lemma \cite{b7}, \cite{b8}, \cite{b28}, \cite{b29}, two-universal hashing \cite{b30} provides the following guarantee. If the output length does not exceed the allowed output length based on the true min-entropy, the statistical distance between the output distribution and the uniform distribution on bit strings of the same length is at most the extractor error.
In other words, for any property of a bit string, the probability that the extracted random bits have that property differs by at most the extractor error from the corresponding probability for ideal random bits of the same length.
The extracted bit string can therefore be treated as uniformly random within this error bound.

Because the true min-entropy of the current extraction window is not directly known during operation, we set the output length using the observation window’s estimate of min-entropy per bit.
Since this estimate can exceed the current extraction window’s true min-entropy per bit, we reduce the estimate by a margin proportional to the observation window’s standard error.

We use CX to denote the method of Choe and Xavier \cite{b13}, which keeps the observation and extraction window sizes fixed.
This study introduces the output-length correction term $g$ into CX’s output-length formula to adjust the output length of the current extraction window according to the degree of between-block heterogeneity.
We set the extractor error to $2^{-64}$ and subtract the corresponding entropy loss of 128 bits.
Because we use increments of $1/128$ for the extraction ratio $m/n$, we round the calculated output length down to a multiple of $\kappa=n/128$ bits.
\begin{equation}
\begin{gathered}
m=\kappa\cdot\max\left(0,\left\lfloor\frac{n(\hat H_W-z\cdot SE_W-g)-128}{\kappa}\right\rfloor\right),\\
\kappa=\frac{n}{128}
\end{gathered}
\label{eq:5}
\end{equation}
Here, the confidence multiplier $z$ specifies how many standard errors to subtract from the observation-window estimate, so the margin is $z\cdot SE_W$.
All else being equal, increasing $z$ decreases the output length or leaves it unchanged.

\subsection{Between-Block Heterogeneity Index}
\label{sec:III-B}

The between-block heterogeneity index measures how much the blockwise min-entropy estimates differ relative to estimation error.
We compute the index using the min-entropy estimates and corresponding standard errors for raw blocks observed before the current extraction window.
We use these earlier blocks because the index is needed to correct the current extraction window’s output length and select the sizes of the next observation and extraction windows before the current window’s blocks have been collected.

We use the $L_r$ most recent raw blocks for the calculation, or all available preceding raw blocks if there are fewer than $L_r$.
If $f$ denotes the position of the first block of the current extraction window, the calculation interval is $[\max(0,f-L_r),f)$, and the number of blocks actually used is $L'=\min(L_r,f)$.

Even when the true min-entropy per bit is the same in every block, the blockwise estimates $\hat h_b$ can differ because of estimation error.
Cochran’s $Q$ \cite{b31} measures the dispersion of these estimates around their weighted mean $\bar h$, taking each block’s standard error into account.
Because estimation precision varies across blocks, we use weights $w_b=1/se_b^2$ when computing $\bar h$, giving greater weight to estimates from blocks with smaller standard errors $se_b$.
To obtain $Q$, we divide the difference between each estimate and $\bar h$ by that block’s standard error, square the result, and sum the squared values.
\begin{equation}
Q=\sum_b w_b(\hat h_b-\bar h)^2,\qquad
w_b=\frac{1}{se_b^2},\qquad
\bar h=\frac{\sum_b w_b\hat h_b}{\sum_b w_b}
\label{eq:6}
\end{equation}
We use the weighted mean $\bar h$ as the reference for measuring blockwise deviations in the heterogeneity calculation, whereas the output-length formula uses $\hat H_W$, the unweighted mean of the blockwise estimates in the observation window.

To interpret the observed $Q$, we consider how often $Q$ would fall within different ranges if the true min-entropy per bit were the same across blocks.
For this purpose, we approximate the distribution of each block’s estimate by a normal distribution centered on that block’s true value, with $se_b$ as an estimate of its standard deviation.
If the estimation errors are independent across blocks and the true values are the same in all blocks, $Q$ approximately follows a chi-square distribution with $L'-1$ degrees of freedom.

We obtain the between-block heterogeneity index $D_{L_r}(f)$ by standardizing the observed $Q$ using this chi-square distribution. Specifically, we subtract the distribution’s mean, $L'-1$, from the observed $Q$ and divide the result by the distribution’s standard deviation, $\sqrt{2(L'-1)}$.
\begin{equation}
D_{L_r}(f)=\frac{Q-(L'-1)}{\sqrt{2(L'-1)}}
\label{eq:7}
\end{equation}
The index increases as the differences among the blockwise estimates grow relative to estimation error.

However, we do not derive the switching threshold or the reference value for output-length correction from the chi-square distribution. Instead, we set each value to the corresponding quantile of the index values computed from the development data, which are used for parameter selection.
In the final configuration, we use $D_{32}(f)$ as the switching signal for the next observation and extraction windows and $D_{16}(f)$ to calculate the output-length correction term for the current extraction window.

If the calculation interval contains a non-estimable block or $L'<2$, the index cannot be calculated. In either case, we set $D_{L_r}(f)=+\infty$ and treat it as always exceeding the switching threshold or the reference value.

\subsection{Output-Length Correction Term}
\label{sec:III-C}

We use the correction term $g$ to account for between-block heterogeneity when setting the output length of the current extraction window.
To calculate $g$, we subtract the reference value $d_0$ from the heterogeneity index $D_{16}(f)$ and multiply the difference by $\alpha$, the coefficient that controls the size of the correction.
\begin{equation}
g=\alpha\bigl(D_{16}(f)-d_0\bigr)
\label{eq:8}
\end{equation}
The output-length formula subtracts $g$ per raw bit, so for an extraction window containing $n$ raw bits, the correction changes the output length by $-ng=-n\alpha\bigl(D_{16}(f)-d_0\bigr)$.
We calculate this change relative to the same window without the correction term ($g=0$), before rounding down and applying the lower bound of 0 bits.
At this stage, the output length decreases by $|ng|$ bits if $g>0$ and increases by $|ng|$ bits if $g<0$.

For $\alpha>0$, the correction adjusts the output length downward when $D_{16}(f)>d_0$ to suppress over-extraction and upward when $D_{16}(f)<d_0$ to limit reductions in the total number of output bits.

We compute $D_{16}$ at each passed block position in the development data and retain only the values that can be calculated.
The quantile level $q_g$ lies between 0 and 1, and we set the reference value $d_0$ to the $q_g$ quantile of the retained index values.
For example, if $q_g=0.5$, then $d_0$ is the median.
For the same data, increasing $q_g$ increases $d_0$ or leaves it unchanged.
Thus, when $\alpha>0$, the range of index values satisfying $D_{16}(f)<d_0$, the condition for adjusting the output length upward, also widens or remains unchanged.

We apply the same correction formula regardless of the size of the current extraction window.
If $\alpha=0$, then $g=0$. If $\alpha>0$ and $D_{16}(f)=+\infty$, we set the output length to 0.

\subsection{Window-Switching Method}
\label{sec:III-D}

To respond to changes in the source, we use the heterogeneity index $D_{32}(f)$ as the switching signal.
We compute this index from raw blocks observed before the current extraction window and compare it with the switching threshold $d_s$ to select the sizes of the next observation and extraction windows.

Here, $W$ and $E$ denote the numbers of blocks in the observation and extraction windows, respectively.
The pair of window sizes $(W,E)$ is $(W_{\mathrm L},E_{\mathrm L})$ for the large window and $(W_{\mathrm S},1)$ for the small window.
We fix the extraction window size for the small window at one block and determine the values of $W_{\mathrm L}$, $E_{\mathrm L}$, and $W_{\mathrm S}$ during parameter selection.

For the next extraction, we use the large window when $D_{32}(f)$ is at or below $d_s$ and the small window when it exceeds $d_s$.
With $W_{\mathrm{next}}$ and $E_{\mathrm{next}}$ denoting the numbers of blocks in the next observation and extraction windows, respectively, the switching rule is as follows.
\begin{equation}
(W_{\mathrm{next}},E_{\mathrm{next}})=
\begin{cases}
(W_{\mathrm L},E_{\mathrm L}), & D_{32}(f)\le d_s,\\
(W_{\mathrm S},1), & D_{32}(f)>d_s.
\end{cases}
\label{eq:9}
\end{equation}
Increasing the extraction window size from one passed block to $E$ passed blocks reduces the entropy loss deduction per raw bit from $128/B$ to $128/(BE)$.
When the blockwise standard errors are similar, increasing the observation window size also decreases $SE_W$ and therefore reduces the $z\cdot SE_W$ deduction.
The purpose of using the large window is to increase the output length per raw bit through these two effects.

However, with a large extraction window, estimates from preceding blocks determine the output length for a longer interval, so the output length can exceed the allowed output length if the source’s min-entropy per bit decreases during that interval.
The purpose of using the small window is to reduce this risk of over-extraction by shortening the interval over which a single estimate determines the output length.

The parameter $q_s$ is the quantile level used to set the switching threshold.
We compute $D_{32}$ at each passed block position in the development data, retain only the values that can be calculated, and set $d_s$ to their $q_s$ quantile.
For the same data, increasing $q_s$ increases $d_s$ or leaves it unchanged.
Thus, the range of index values satisfying $D_{32}(f)\le d_s$, the condition for selecting the large window, also widens or remains unchanged.

For the first extraction window, we use CX’s window sizes, $W$ for observation and $E=1$ for extraction.

\subsection{Processing Steps for Each Extraction Window}
\label{sec:III-E}

In Steps 1 to 3, we use only the raw blocks observed before the first block $f$ of the current extraction window to determine that window’s output length and the sizes of the next observation and extraction windows.

\begin{enumerate}
\item The estimation module calculates the observation window’s min-entropy estimate $\hat H_W$ and standard error $SE_W$.
\item The output-length calculation module computes the output-length correction term $g$ from the heterogeneity index $D_{16}(f)$ and determines the output length $m$ of the current extraction window.
\item The estimation module computes the heterogeneity index $D_{32}(f)$, and the window-switching module compares it with the switching threshold $d_s$ to select the sizes of the next observation and extraction windows.
\item If the output length $m$ is positive, then once $E$ blocks have passed the health tests, the extractor takes their raw bits as input and outputs $m$ random bits.
\item The next extraction window starts at the first passed block after the last block of the current extraction window.
\end{enumerate}

\section{Experimental Methods and Results}
\label{sec:experiments}

\subsection{Experimental Setup and Parameter Selection}
\label{sec:IV-A}

\subsubsection{Baseline Methods}

The proposed method and the baseline methods CX, CX+ADWIN, and CX+PH use the same first-order Markov estimator.
The three baseline methods set the output-length correction term $g$ to 0.
Because we replaced CX’s most common value (MCV) estimator with the first-order Markov estimator, we reselect the parameters $(B,W,E,z)$ using the development data.
CX+ADWIN and CX+PH follow the proposed method’s window-switching procedure, changing only the switching criterion. In place of the heterogeneity index, they use alarms from ADWIN and the Page–Hinkley test, respectively.
We thus compare the proposed method’s performance with that of the two baselines that switch windows in response to alarms from these widely used change detection methods.

CX+ADWIN monitors two fractions for each raw block: the fraction of adjacent bit pairs whose second bit is 1 and the fraction of pairs whose two bits differ \cite{b23}.
CX+ADWIN divides up to 128 of the most recent blocks into an earlier and a later segment. It varies the cut point and compares the segment means for each fraction.
If the absolute difference between the segment means for either fraction is at least the threshold $\varepsilon$, CX+ADWIN raises an alarm and removes the oldest blocks one at a time until no split meets this condition.
\begin{equation}
\varepsilon=\sqrt{\frac{1}{2}\left(\frac{1}{n_{\mathrm{old}}}+\frac{1}{n_{\mathrm{new}}}\right)\ln\frac{4(n_{\mathrm{old}}+n_{\mathrm{new}})}{\delta_{\mathrm{AD}}}}
\label{eq:10}
\end{equation}
Here, $n_{\mathrm{old}}$ and $n_{\mathrm{new}}$ denote the numbers of bit pairs in the earlier and later segments, respectively. Each equals the number of blocks in its segment multiplied by $B-1$.
In ADWIN \cite{b23}, $\delta_{\mathrm{AD}}$ is the parameter used to set an upper bound on the false positive probability at a single time step when the mean is constant.
For the same two segments, a smaller $\delta_{\mathrm{AD}}$ gives a larger threshold $\varepsilon$, so a larger difference between the means is needed to trigger an alarm.
In this experiment, we select $\delta_{\mathrm{AD}}$ from the candidate values using the development data.

CX+PH applies a two-sided Page–Hinkley test \cite{b17}, \cite{b24}, \cite{b25}.
For each block after the last alarm, the test subtracts the cumulative mean from the block’s min-entropy estimate for the upward direction and reverses the subtraction for the downward direction. It then subtracts the tolerance $\delta_{\mathrm{PH}}$ from each difference and accumulates the two results separately.
If the difference between either cumulative value and its minimum to date exceeds the alarm threshold $\lambda$, the test raises an alarm and resets the cumulative statistics.
We set $\delta_{\mathrm{PH}}$ and $\lambda$ by multiplying the median blockwise standard error in the development data by their respective multipliers. We select these multipliers jointly by comparing candidate configurations on the same data.

Both detectors also raise an alarm when a block is non-estimable. In this case, CX+ADWIN resets its monitoring window, and CX+PH resets its cumulative statistics.
Each method selects the small window for the next extraction if its detector raises at least one alarm in the $L_r$ raw blocks preceding the first block of the current extraction window; otherwise, it selects the large window.
The candidate values for the window sizes and $z$, the configuration of the first extraction window, and the processing steps for each extraction window are the same as those used in the proposed method.

In this experiment, we do not perform hash extraction. Instead, we use the data-generating model to obtain a lower bound on the allowed output length for each extraction window. For each method, we flag an extraction window for over-extraction if the calculated output length exceeds the bound for that window.

\subsubsection{Simulated Data}

\begin{figure*}[!t]
\centering
\includegraphics[width=\textwidth]{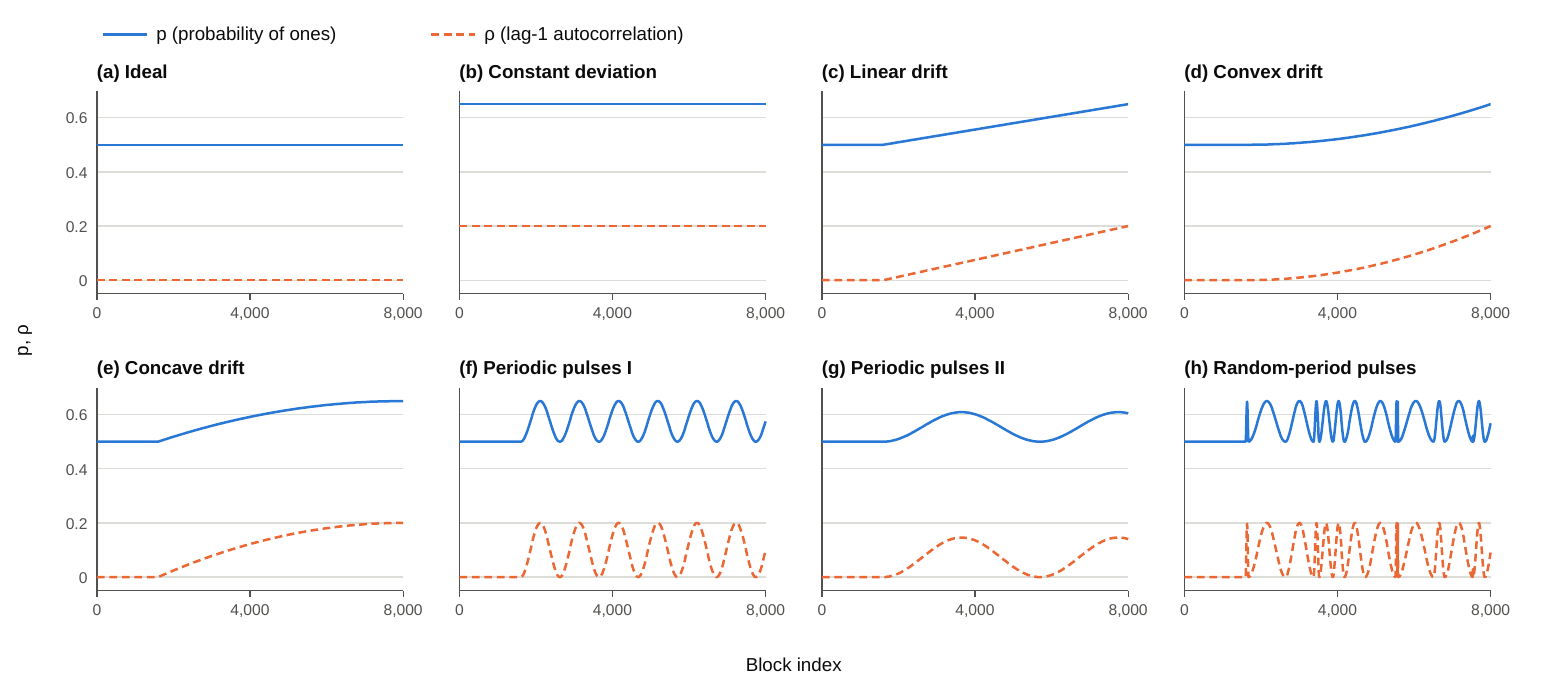}
\caption{Examples of how the probability of ones and the lag-1 autocorrelation vary with block position in the eight types of simulated data}
\label{fig:datatypes}
\end{figure*}

In a physical QRNG, the true min-entropy is unknown, making it difficult to check directly whether the output length exceeds the allowed output length.
To evaluate over-extraction, we generate 16,384,000 bits per file using a first-order Markov model that specifies the probability of ones $p_i$ and the lag-1 autocorrelation $\rho_i$ at each bit position $i$.
\begin{equation}
\begin{gathered}
P(X_i=1\mid X_{i-1}=x)=p_i+\rho_i\sqrt{\frac{v_i}{v_{i-1}}}\,(x-p_{i-1}),\\
v_i=p_i(1-p_i)
\end{gathered}
\label{eq:11}
\end{equation}
In Fig.~\ref{fig:datatypes}, the solid line shows the probability of ones $p$, and the dashed line shows the lag-1 autocorrelation $\rho$.
Panels (a) to (h) correspond to the data types Ideal, Constant deviation, Linear drift, Convex drift, Concave drift, Periodic pulses I, Periodic pulses II, and Random-period pulses, respectively.
We keep the lag-1 autocorrelation at 0 when only the probability of ones is biased, and we keep the probability of ones at 0.5 when only the lag-1 autocorrelation is specified.

For Ideal, we set $p=0.5$ and $\rho=0$. For Constant deviation, the specified conditions remain constant throughout the file.
For the six types in panels (c) to (h), we use the first 20\% of the file as the pre-change segment and vary the conditions thereafter.
For each variable that changes after the pre-change segment, we choose only its initial value at random.
When we vary the probability of ones, we draw its initial value $p_0$ uniformly from 0.475 to 0.525. When we vary the lag-1 autocorrelation, we draw its initial value $\rho_0$ uniformly from −0.02 to 0.02.
For Linear drift, the variable changes linearly from its initial value to its target value after the pre-change segment.
The relative position $u$ ranges from 0 at the end of the pre-change segment to 1 at the end of the file.
For Convex drift and Concave drift, the variable moves from its initial value toward its target value by fractions $u^2$ and $1-(1-u)^2$ of the total change, respectively.
For Periodic pulses I, Periodic pulses II, and Random-period pulses, we use cosine pulses to vary the probability of ones or the lag-1 autocorrelation.
Periodic pulses II uses a wider set of peak values and periods than Periodic pulses I.
We reserve Random-period pulses for evaluation and exclude this type from method design and parameter selection because its periods and change points are difficult to predict.

The development data comprise seven types, and the test data comprise eight types, including Random-period pulses.
For Constant deviation and Linear drift in the development data, we choose values of $p$ from 0.15 to 0.85 and values of $\rho$ from −0.35 to 0.35, both in increments of 0.05, and use them individually or in combination.
We use the same generation conditions for types common to both datasets, except that the test data use only a subset of those conditions for Constant deviation and Linear drift.
We generate each dataset three times, using different random numbers for each simulation run.

\subsubsection{Allowed Output Length and Classification of Over-Extraction}

Each method sets the output length $m$ using blocks observed before the current extraction window.
For evaluation, we use the block positions in each method’s extraction window and the data-generating model to find the maximum probability $P_{\max}$ over all possible bit strings for that window and then compute the window’s true min-entropy $K$.
\begin{equation}
K=-\log_2 P_{\max}
\label{eq:12}
\end{equation}
The extraction window excludes blocks that failed at least one health test. If failed blocks separate two passed blocks, we obtain the effective transition probability across the gap by summing the probabilities of all paths that connect the two boundary bit values through the intervening failed blocks.
When using the Viterbi algorithm \cite{b32} to find $P_{\max}$, we compute an interval for $\log_2 P_{\max}$ to account for rounding error.
We negate the upper bound of this interval to obtain the lower bound $K_{\mathrm{lo}}$ on the window’s min-entropy.
For first-order Markov data of type Ideal, $K=n$, so we use $K_{\mathrm{lo}}=n$.

From the lower bound $K_{\mathrm{lo}}$ on the min-entropy, we obtain the lower bound $C_{\mathrm{lo}}$ on the allowed output length.
\begin{equation}
C_{\mathrm{lo}}=\max(0,\lfloor K_{\mathrm{lo}}-128\rfloor)
\label{eq:13}
\end{equation}
If the observation window contains a non-estimable block, we skip the current extraction window.
For the remaining windows, we classify those with $m=0$ as zero-output windows, accept those with $0<m\le C_{\mathrm{lo}}$, and flag those with $m>C_{\mathrm{lo}}$ for over-extraction.
Because we use the lower bound for classification, a window can be flagged for over-extraction even when its output length does not exceed the actual allowed output length.

\subsubsection{Selection Metrics and the Two Criteria}

We determine both a dominance-selected configuration and an over-extraction-capped configuration for each of the three methods that switch between the large and small windows: the proposed method, CX+ADWIN, and CX+PH.
The dominance criterion considers both output gains and the suppression of over-extraction relative to CX. For each type in the development data, the over-extraction-cap criterion sets an upper bound on the fraction of raw bits in windows flagged for over-extraction.

When configuration $\theta$ is applied to type $t$ in the development data, $R_t$ is the fraction of all raw bits of that type that belong to flagged windows.
The total output length over accepted windows $A_t$ is the sum of the output lengths of the accepted windows and excludes the entire output length of every flagged window.
\begin{equation}
R_t(\theta)=\frac{\sum_{j\in\mathcal{I}_t(\theta)}n_j \cdot \mathds{1}[m_j>C_{\mathrm{lo},j}]}{T_t}
\label{eq:14}
\end{equation}
\begin{equation}
A_t(\theta)=\sum_{j\in\mathcal{I}_t(\theta)}m_j\cdot\mathds{1}[0<m_j\leq C_{\mathrm{lo},j}]
\label{eq:15}
\end{equation}
The indicator function $\mathds{1}[\cdot]$ equals 1 when the condition in brackets holds and 0 otherwise.
Here, $\mathcal{I}_t(\theta)$ is the set of extraction windows for that type, and $n_j$ is the number of raw bits in window $j$.
The denominator $T_t$ counts all raw bits in the files of that type, including unused bits at the beginning and end of each file and bits from blocks that failed at least one health test.

\begin{table*}[!b]
\centering
\footnotesize
\renewcommand{\arraystretch}{1.1}
\caption{Parameter selection results for each method using the development data}
\label{tab:params}
\begin{tabular}{p{1.5cm}p{7.4cm}p{7.4cm}}
\hline
Method & Dominance-selected configuration & Over-extraction-capped configuration \\
\hline
Proposed & $D_{32}$, $q_s=0.95$, $d_s=1.778$, $\alpha=0.003$, $q_g=0.5$, $d_0=-0.458$, $(W_{\mathrm L},E_{\mathrm L})=(2,4)$, $(W_{\mathrm S},1)=(1,1)$ & $D_{32}$, $q_s=0.95$, $d_s=1.778$, $\alpha=0.003$, $q_g=0.98$, $d_0=2.459$, $(W_{\mathrm L},E_{\mathrm L})=(2,4)$, $(W_{\mathrm S},1)=(1,1)$ \\
CX+ADWIN & $\delta_{\mathrm{AD}}=0.05$, $L_r=16$, $(W_{\mathrm L},E_{\mathrm L})=(2,1)$, $(W_{\mathrm S},1)=(1,1)$ & $\delta_{\mathrm{AD}}=10^{-6}$, $L_r=32$, $(W_{\mathrm L},E_{\mathrm L})=(4,4)$, $(W_{\mathrm S},1)=(1,1)$ \\
CX+PH & $\lambda=64\cdot se_{\mathrm{med}}$, $\delta_{\mathrm{PH}}=0.5\cdot se_{\mathrm{med}}$, $L_r=32$, $(W_{\mathrm L},E_{\mathrm L})=(2,1)$, $(W_{\mathrm S},1)=(1,1)$ & $\lambda=4\cdot se_{\mathrm{med}}$, $\delta_{\mathrm{PH}}=0.5\cdot se_{\mathrm{med}}$, $L_r=32$, $(W_{\mathrm L},E_{\mathrm L})=(4,4)$, $(W_{\mathrm S},1)=(1,1)$ \\
\hline
\end{tabular}
\end{table*}

Following Choe and Xavier \cite{b13}, we use 3.09 as the largest candidate value for $z$. At this value, the probability that $\hat H_W-z\cdot SE_W$ exceeds the true min-entropy per bit is approximately 0.001 under a normal approximation.
Before parameter selection, we set the upper bound on $R_t$ for the development data to 0.001, taking into account both this approximate probability and the levels of $R_t$ that can be measured in the experiment.
To select the over-extraction-capped configuration, we first identify the candidates that satisfy $R_t\le0.001$ for all seven types in the development data.
For type $t$, we define $A_t^*$ as the largest total accepted output among the candidate fixed CX configurations that satisfy $R_t\le0.001$ for that type.
For each type, we compute the output ratio $\psi_t(\theta)$ relative to the type-specific CX benchmark $A_t^*$. Because the source type is not known in advance, we use the minimum of these ratios across types as the worst-case relative output $\psi_{\min}(\theta)$.
\begin{equation}
\psi_t(\theta)=\frac{A_t(\theta)}{A_t^*},\qquad
\psi_{\min}(\theta)=\min_t\psi_t(\theta)
\label{eq:16}
\end{equation}
Among the candidates that meet the cap for all seven types, we select the configuration with the highest worst-case relative output.
If candidates tie on worst-case relative output, we prefer the one with the higher pooled fraction of raw bits in accepted windows across all types. If they also tie on this fraction, we prefer the one with the lower pooled fraction of raw bits in flagged windows.
We resolve any remaining ties using the predefined candidate order.
We apply the same criterion to select the fixed CX configuration.

Under the dominance criterion, configuration $\theta$ dominates the selected fixed CX configuration $\theta_{\mathrm{CX}}$ for type $t$ if its fraction of raw bits in flagged windows is no higher and its total accepted output is higher.
\begin{equation}
R_t(\theta)\leq R_t(\theta_{\mathrm{CX}}), \qquad A_t(\theta)>A_t(\theta_{\mathrm{CX}})
\label{eq:17}
\end{equation}
The worst-case relative output of the selected fixed CX configuration is 0.722.
Among the candidates with a worst-case relative output at least this high, we select the configuration that dominates CX on the greatest number of types.
If candidates tie on this count, we average $A_t(\theta)/A_t(\theta_{\mathrm{CX}})$ for each tied candidate over only the types for which it dominates CX and prefer the candidate with the higher mean.
If the means are also tied, we use the predefined candidate order.

\subsubsection{Configurations Selected Using the Development Data}

We use the over-extraction-cap criterion to select the fixed CX configuration.
Of the 1,280 candidates, we retain those that satisfy $R_t\le0.001$ for all seven types in the development data and select $(B,W,E,z)=(2048,1,1,3.09)$, which has the highest worst-case relative output among them.

For the three methods that switch between the large and small windows, we fix $B=2048$ and evaluate each method’s candidate configurations under both selection criteria.
Appendix~\ref{app:A} lists the candidate values, the conditions for combining them, and the number of candidates for each method.

To determine how many blocks to use for the heterogeneity index in output-length correction, we compared several block counts in preliminary experiments. We selected 16 blocks and keep this block count fixed during parameter selection.
Using the development data, we also evaluated candidate switching signals for the proposed method in combination with the other parameter values. Both selection criteria yielded the same signal, $D_{32}$.

With the dominance-selected configurations, all three methods dominated CX on all seven types in the development data.
The worst-case relative output was 0.847 for the proposed method and 0.764 for both CX+ADWIN and CX+PH.
With the over-extraction-capped configurations, CX+ADWIN had the highest worst-case relative output at 0.883, followed by CX+PH at 0.870 and the proposed method at 0.863.

Both selection criteria yielded the same confidence multiplier, $z=3.09$, for all three methods, and we froze each configuration before applying it to the test data.
For CX+ADWIN and CX+PH, however, we changed the selection procedure under the dominance criterion after the initial evaluation. Using only the development data, we then reselected the configurations for these two methods under the revised procedure and applied them to the same test data.

In Table~\ref{tab:params}, $se_{\mathrm{med}}$ for CX+PH is the median of the blockwise standard errors in the development data and is approximately 0.0297.

\begin{table*}[!t]
\centering
\footnotesize
\renewcommand{\arraystretch}{1.1}
\caption{Total accepted output and fraction of flagged windows for the dominance-selected configurations on the test data. Each entry gives the total accepted output (Mbits) / the fraction of flagged windows (\%).}
\label{tab:3-1}
\begin{tabular}{lcccc}
\hline
Type & CX & CX+ADWIN & CX+PH & Proposed \\
\hline
Ideal & 38.0 / 0 & 39.7 / 0 & 39.7 / 0 & 42.2 / 0 \\
Constant deviation & 143.7 / 0.032 & 150.1 / 0.022 & 150.1 / 0.022 & 161.1 / 0 \\
Linear drift & 103.1 / 0.011 & 108.0 / 0.008 & 107.9 / 0.008 & 114.9 / 0 \\
Convex drift & 105.9 / 0.008 & 110.8 / 0.010 & 110.7 / 0.010 & 117.8 / 0.011 \\
Concave drift & 99.0 / 0.018 & 103.6 / 0.018 & 103.5 / 0.018 & 110.4 / 0.016 \\
Periodic pulses I & 206.7 / 0.037 & 210.6 / 0.038 & 213.8 / 0.044 & 221.5 / 0.022 \\
Random-period pulses & 119.2 / 0.090 & 121.5 / 0.098 & 123.4 / 0.170 & 128.5 / 0.127 \\
Periodic pulses II & 794.3 / 0.031 & 821.5 / 0.029 & 828.0 / 0.026 & 873.7 / 0.021 \\
\hline
\end{tabular}
\end{table*}

\begin{table*}[!t]
\centering
\footnotesize
\renewcommand{\arraystretch}{1.1}
\caption{Total accepted output and fraction of flagged windows for the dominance-selected configurations on the unseen-condition data. Each entry gives the total accepted output (Mbits) / the fraction of flagged windows (\%).}
\label{tab:3-2}
\begin{tabular}{lcccc}
\hline
Type & CX & CX+ADWIN & CX+PH & Proposed \\
\hline
Constant deviation & 68.5 / 0.009 & 72.6 / 0.001 & 72.6 / 0.001 & 81.5 / 0 \\
Linear drift & 84.5 / 0.021 & 88.6 / 0.022 & 88.5 / 0.022 & 95.3 / 0.005 \\
Convex drift & 98.7 / 0.013 & 103.5 / 0.013 & 103.3 / 0.010 & 110.4 / 0.005 \\
Concave drift & 94.1 / 0.018 & 98.6 / 0.018 & 98.5 / 0.019 & 105.2 / 0.011 \\
Periodic pulses I & 214.3 / 0.023 & 218.3 / 0.023 & 222.3 / 0.022 & 233.2 / 0.014 \\
Random-period pulses & 124.5 / 0.053 & 126.8 / 0.064 & 128.9 / 0.106 & 134.5 / 0.118 \\
Periodic pulses II & 785.9 / 0.027 & 807.4 / 0.029 & 815.4 / 0.034 & 856.2 / 0.033 \\
\hline
\end{tabular}
\end{table*}

\begin{table*}[!t]
\centering
\footnotesize
\renewcommand{\arraystretch}{1.1}
\caption{Total accepted output and fraction of flagged windows for the over-extraction-capped configurations on the test data. Each entry gives the total accepted output (Mbits) / the fraction of flagged windows (\%).}
\label{tab:3-3}
\begin{tabular}{lcccc}
\hline
Type & CX & CX+ADWIN & CX+PH & Proposed \\
\hline
Ideal & 38.0 / 0 & 43.2 / 0 & 43.1 / 0 & 42.6 / 0 \\
Constant deviation & 143.7 / 0.032 & 166.2 / 0.030 & 162.5 / 0.039 & 163.2 / 0.140 \\
Linear drift & 103.1 / 0.011 & 118.3 / 0.006 & 115.0 / 0.020 & 116.2 / 0.016 \\
Convex drift & 105.9 / 0.008 & 121.2 / 0.022 & 118.1 / 0.035 & 119.1 / 0.016 \\
Concave drift & 99.0 / 0.018 & 113.8 / 0.017 & 110.4 / 0.017 & 111.7 / 0.038 \\
Periodic pulses I & 206.7 / 0.037 & 218.5 / 0.054 & 219.6 / 0.068 & 224.4 / 0.057 \\
Random-period pulses & 119.2 / 0.090 & 125.6 / 0.146 & 126.4 / 0.198 & 130.1 / 0.212 \\
Periodic pulses II & 794.3 / 0.031 & 879.8 / 0.042 & 851.9 / 0.040 & 884.0 / 0.063 \\
\hline
\end{tabular}
\end{table*}

\begin{table*}[!t]
\centering
\footnotesize
\renewcommand{\arraystretch}{1.1}
\caption{Total accepted output and fraction of flagged windows for the over-extraction-capped configurations on the unseen-condition data. Each entry gives the total accepted output (Mbits) / the fraction of flagged windows (\%).}
\label{tab:3-4}
\begin{tabular}{lcccc}
\hline
Type & CX & CX+ADWIN & CX+PH & Proposed \\
\hline
Constant deviation & 68.5 / 0.009 & 84.8 / 0 & 84.3 / 0.004 & 83.2 / 0.020 \\
Linear drift & 84.5 / 0.021 & 98.4 / 0.033 & 95.8 / 0.014 & 96.5 / 0.041 \\
Convex drift & 98.7 / 0.013 & 113.7 / 0 & 110.3 / 0.013 & 111.7 / 0.027 \\
Concave drift & 94.1 / 0.018 & 108.6 / 0.028 & 104.9 / 0.013 & 106.5 / 0.058 \\
Periodic pulses I & 214.3 / 0.023 & 225.5 / 0.030 & 227.6 / 0.032 & 236.1 / 0.051 \\
Random-period pulses & 124.5 / 0.053 & 131.3 / 0.096 & 131.5 / 0.174 & 136.1 / 0.180 \\
Periodic pulses II & 785.9 / 0.027 & 853.7 / 0.040 & 841.6 / 0.052 & 866.3 / 0.083 \\
\hline
\end{tabular}
\end{table*}

\subsection{Performance Evaluation and Discussion}
\label{sec:IV-B}

\subsubsection{Test Data}

We use eight types of test data that share no raw bits with the development data.
The unseen-condition data are test data generated under previously unseen conditions. For these data, we randomly draw condition values from within the generation range of the development and test data, excluding values used in either dataset. Here, a condition value is the value of an individual variable in a generation condition.
The unseen-condition data comprise seven types, excluding Ideal because it has no condition value to vary.

We generate the second-order Markov data under the same generation conditions as the test data, preserving the first-order transition statistics while introducing dependence on the bit two positions earlier.
We define the hidden loss as the relative reduction in min-entropy per bit in the second-order model compared with the first-order model with the same first-order transition statistics.
For these data, we still set the output length using the min-entropy per bit estimated by the first-order Markov estimator.
To flag windows for over-extraction, we use the lower bound on the allowed output length obtained from the true min-entropy of the second-order model that generated the data.

For each condition, we pool the results of three simulation runs, using different random numbers to generate the data in each run.

\begin{table*}[!b]
\centering
\footnotesize
\renewcommand{\arraystretch}{1.1}
\caption{Results by type with and without the output-length correction term for the dominance-selected configuration of the proposed method. Each entry gives the results in the order without correction → with correction. A dash (—) indicates a type absent from the dataset.}
\label{tab:3-5}
\begin{tabular}{l>{\centering\arraybackslash}p{3.0cm}>{\centering\arraybackslash}p{3.0cm}>{\centering\arraybackslash}p{3.0cm}>{\centering\arraybackslash}p{3.0cm}}
\hline
Type & Output bits in accepted windows, test data (Mbits) & Fraction of flagged windows, test data (\%) & Output bits in accepted windows, unseen-condition data (Mbits) & Fraction of flagged windows, unseen-condition data (\%) \\
\hline
Ideal & 42.0 → 42.2 & 0 → 0 & — & — \\
Constant deviation & 161.2 → 161.1 & 0.022 → 0 & 81.6 → 81.5 & 0.004 → 0 \\
Linear drift & 114.7 → 114.9 & 0.016 → 0 & 95.3 → 95.3 & 0.010 → 0.005 \\
Convex drift & 117.6 → 117.8 & 0.016 → 0.011 & 110.3 → 110.4 & 0.016 → 0.005 \\
Concave drift & 110.4 → 110.4 & 0.032 → 0.016 & 105.2 → 105.2 & 0.026 → 0.011 \\
Periodic pulses I & 224.0 → 221.5 & 0.057 → 0.022 & 233.6 → 233.2 & 0.032 → 0.014 \\
Random-period pulses & 129.6 → 128.5 & 0.262 → 0.127 & 135.2 → 134.5 & 0.191 → 0.118 \\
Periodic pulses II & 876.1 → 873.7 & 0.040 → 0.021 & 859.3 → 856.2 & 0.060 → 0.033 \\
\hline
\end{tabular}
\end{table*}

\subsubsection{Output and Over-Extraction in First-Order Markov Data}

In the results tables, output denotes the total accepted output for each type. To calculate the fraction of flagged windows for each type, we pool the window counts across all its conditions and divide the number of flagged windows by the total number of windows.
The total number of windows includes skipped windows and zero-output windows.

In Table~\ref{tab:3-1}, the proposed method yielded a higher total accepted output than all three baseline methods for all eight types in the test data, with increases of 7.2\% to 12.1\% over CX.
However, its fraction of flagged windows was higher than that of all three baseline methods for Convex drift and higher than that of CX and CX+ADWIN for Random-period pulses.

In Table~\ref{tab:3-2}, the proposed method yielded a higher total accepted output than all three baseline methods for all seven types in the unseen-condition data, with increases of 8.0\% to 19.0\% over CX.
Its fraction of flagged windows was lower than those of all three baseline methods for five of the seven types.
However, this fraction was higher than those of all three baseline methods for Random-period pulses and higher than those of CX and CX+ADWIN for Periodic pulses II.

For the over-extraction-capped configurations in Table~\ref{tab:3-3}, the proposed method yielded a higher total accepted output than CX for all eight types in the test data but also had a higher fraction of flagged windows for seven of them.
Its total accepted output was lower than that of CX+ADWIN for five types.

In Table~\ref{tab:3-4}, the proposed method yielded a higher total accepted output than CX for all seven types in the unseen-condition data, but its fraction of flagged windows was higher than those of all three baseline methods for every type.
Its total accepted output was lower than that of CX+ADWIN for four types.

\subsubsection{Output and Over-Extraction in Second-Order Markov Data}

In the second-order Markov data, $\eta$ is the dependence coefficient between the current bit and the bit two positions earlier.
When $\eta<0$, the two bits tend to have the same value, and when $\eta>0$, they tend to differ.

For each sign of $\eta$, we use six levels of hidden loss, corresponding to reductions of 2.5\%, 5\%, 7.5\%, 10\%, 15\%, and 20\% in the second-order model’s min-entropy per bit relative to the first-order model.
To generate the data for given values of $p$ and $\rho$, we increase $\lvert\eta\rvert$ from 0 while keeping the specified sign of $\eta$ and select the first value of $\eta$ that yields the target reduction.
We apply the first-order Markov estimator to the resulting second-order Markov data and aggregate the results across the six levels for each type to obtain the total accepted output and the fraction of flagged windows.

Tables~\ref{tab:B-1} to~\ref{tab:B-4} in Appendix~\ref{app:B} present the results for each type.
For each of the four combinations of the sign of the dependence coefficient and the selection criterion, the three methods that switch between the large and small windows yielded a lower total accepted output than CX for all eight types.
Their fractions of flagged windows were also higher than the corresponding fractions for CX in all but one case.
The only exception occurred for Periodic pulses I with $\eta<0$, where 24.3\% of windows were flagged for the proposed method’s dominance-selected configuration, compared with 25.1\% for CX.

\subsubsection{Effects of Window Switching and the Output-Length Correction Term}

To distinguish the effects of window switching from those of the output-length correction term, we disable the correction term by setting $\alpha=0$ in the proposed method’s dominance-selected configuration and compare its total accepted output with that of the fixed-window method CX.
We then hold the window-switching rule and all other parameters fixed and compare the total accepted output and the fraction of flagged windows with and without the correction term $g$.
Because $g$ adjusts only the output length of the current extraction window, both cases have identical extraction windows and the same total number of windows.

In Table~\ref{tab:3-5}, the value to the left of each arrow is the result with window switching alone, and the value to the right is the result with both window switching and the output-length correction term.
For all eight types in the test data, the proposed method with window switching alone yielded a total accepted output 8.4\% to 12.2\% higher than that of the fixed-window method CX in Table~\ref{tab:3-1}.
For all seven types in the unseen-condition data, its total accepted output was also 8.6\% to 19.1\% higher than that of CX in Table~\ref{tab:3-2}.

When we applied $g$ to the output lengths of the same extraction windows in the test data, the number of flagged windows for Ideal remained 0, and the fraction of flagged windows decreased for each of the other seven types.
Across the eight types, the total number of flagged windows decreased from 282 to 130, and the percentage changes in the total accepted output, calculated for each type from the values in Table~\ref{tab:3-5}, ranged from −1.1\% to +0.5\%.

The fraction of flagged windows also decreased for all seven types in the unseen-condition data.
The total number of flagged windows decreased from 282 to 156, and the percentage changes in the total accepted output across types ranged from −0.5\% to +0.1\%.
In both datasets, each type other than Periodic pulses I, Random-period pulses, and Periodic pulses II had at most seven flagged windows, making it difficult to assess how much the correction term suppresses over-extraction for these types.

In the second-order Markov data, the effect of the correction term $g$ differed with the sign of the dependence coefficient.
For $\eta<0$, applying $g$ reduced the fraction of flagged windows for the seven types other than Ideal, and the percentage changes in the total accepted output across types ranged from −0.8\% to +2.6\%.
For $\eta>0$, however, the fraction of flagged windows increased for the six types other than Random-period pulses and Periodic pulses II, and the total accepted output decreased by 0.9\% to 2.1\% for all types.

For each type in the development data, Table~\ref{tab:3-6} reports the numbers of times the proposed method selected the large and small windows under its dominance-selected configuration, along with the fraction of selections in which it chose the small window.

\begin{table}[!t]
\centering
\footnotesize
\renewcommand{\arraystretch}{1.1}
\caption{Counts of large and small windows selected by the proposed method and the fraction of selections using the small window for the dominance-selected configuration on the development data}
\label{tab:3-6}
\begin{tabular}{l>{\raggedleft\arraybackslash}p{1.45cm}>{\raggedleft\arraybackslash}p{1.45cm}>{\raggedleft\arraybackslash}p{1.45cm}}
\hline
Type & Number of selections of the large window $(2,4)$ & Number of selections of the small window $(1,1)$ & Fraction of selections using the small window (\%) \\
\hline
Ideal & 5,994 & 3 & 0.05 \\
Constant deviation & 1,153,783 & 131,504 & 10.2 \\
Linear drift & 1,252,435 & 84,628 & 6.3 \\
Convex drift & 17,857 & 508 & 2.8 \\
Concave drift & 17,702 & 1,141 & 6.1 \\
Periodic pulses I & 26,635 & 61,326 & 69.7 \\
Periodic pulses II & 123,684 & 104,775 & 45.9 \\
\hline
\end{tabular}
\end{table}

For Ideal, the proposed method selected the large window almost every time, whereas for Periodic pulses I, it selected the small window more often than the large window.

To distinguish the output gain due to the large window from the effect of switching to the small window, we compared two configurations on the development data. One used only the large window $(2,4)$, and the other switched between that window and the small window $(1,1)$.
We did not apply the output-length correction term in either case.

With the large window alone, the fractions of raw bits in flagged windows were 1.019\% for Periodic pulses I and 0.168\% for Periodic pulses II, both above the 0.1\% cap used to select the over-extraction-capped configuration. With window switching, these fractions decreased to 0.061\% and 0.040\%, respectively.
The fraction was at most 0.1\% for each of the seven types.

For six of the seven types, window switching yielded a lower total accepted output than using the large window alone, with a maximum decrease of 3.2\%.
Thus, switching to the small window retained most of the total accepted output obtained with the large window alone while reducing the fraction of raw bits in flagged windows to 0.1\% or less for Periodic pulses I and Periodic pulses II.

\subsubsection{Limitations of the Proposed Method}

The preceding experiments examined whether the proposed method could increase the total accepted output while suppressing over-extraction under various source conditions.
Under the dominance-selected configuration, the large windows flagged for over-extraction in the Random-period pulses test data had a lower true min-entropy per bit than the mean of the true values for the immediately preceding passed blocks.
This result shows that if the source’s min-entropy per bit decreases after a large window is selected, the output length based on estimates from preceding blocks can exceed the allowed output length.

The second-order Markov data used in the experiments exhibited a reduction in min-entropy per bit that was not apparent in the first-order transition statistics, and windows were still flagged for over-extraction after output-length correction.
The min-entropy per bit can be overestimated if the source’s actual dependence structure does not match the assumptions of the model used for estimation.
We found that the output length may not fully reflect a reduction in min-entropy that the model fails to capture, because both window switching and output-length correction rely on this estimate.

We also do not provide a theoretical upper bound on the probability that the proposed method’s output length exceeds the allowed output length during operation.
The 0.1\% cap used to select the over-extraction-capped configuration applies to the fraction of raw bits in flagged windows for each type in the development data. This criterion alone does not guarantee that the probability of over-extraction during operation is at most 0.1\%.

\FloatBarrier

\section{Conclusion}
\label{sec:conclusion}
\begin{table*}[!t]
\centering
\footnotesize
\renewcommand{\arraystretch}{1.1}
\caption{Candidate parameter values compared on the development data for each method}
\label{tab:A-1}
\begin{tabular}{p{3.9cm}p{2.3cm}p{10.0cm}}
\hline
Method & Parameter & Candidate values \\
\hline
All methods & $z$ & 1, 1.645, 2.326, 2.576, 3.09. These values follow Table 5 of Choe and Xavier \cite{b13}. \\
CX & $B$ & 128, 256, 512, 1024, 2048, 4096, 8192, 16384 \\
CX & $W$ & 1, 2, 4, 8, 16, 32, 64, 128 \\
CX & $E$ & 1, 4, 16, 64 \\
Proposed, CX+ADWIN, CX+PH & $B$ & 2048 (fixed) \\
Proposed, CX+ADWIN, CX+PH & $(W_{\mathrm L},E_{\mathrm L})$ & $W_{\mathrm L}\in\{1,2,4,8,16\}$, $E_{\mathrm L}\in\{1,4,16,64\}$ \\
Proposed, CX+ADWIN, CX+PH & $(W_{\mathrm S},1)$ & $W_{\mathrm S}\in\{1,2,4\}$ \\
Proposed & Switching signal & The heterogeneity index $D_{L_r}$ ($L_r=4,8,16,32$), $S_2$ (the recent drop in the estimate divided by the standard error, using the preceding 4 blocks), or $S_3$ (the downward slope divided by the standard error, using the same 4 blocks) \\
Proposed & $q_s$ & 0.5, 0.75, 0.9, 0.95, 0.98, 0.99, 0.995 \\
Proposed & Configuration for $g$ & $\alpha=0$, or $\alpha\in\{0.0001,0.0003,0.001,0.003\}$ × $q_g\in\{0.5,0.9,0.98\}$ \\
CX+ADWIN & $\delta_{\mathrm{AD}}$ & $10^{-6},10^{-5},10^{-4},10^{-3},0.002,0.005,0.01,0.02,0.05,0.1,0.3$ \\
CX+ADWIN, CX+PH & $L_r$ & 4, 8, 16, 32 \\
CX+PH & $\lambda$ & $\{2,4,8,16,32,64,128\}\cdot se_{\mathrm{med}}$ \\
CX+PH & $\delta_{\mathrm{PH}}$ & $\{0,0.5,1\}\cdot se_{\mathrm{med}}$ \\
\hline
\end{tabular}
\end{table*}

\begin{table*}[!b]
\centering
\footnotesize
\renewcommand{\arraystretch}{1.1}
\caption{Total accepted output and fraction of flagged windows for the dominance-selected configurations on the second-order Markov data with $\eta<0$. Each entry gives the total accepted output (Mbits) / the fraction of flagged windows (\%).}
\label{tab:B-1}
\begin{tabular}{lcccc}
\hline
Type & CX & CX+ADWIN & CX+PH & Proposed \\
\hline
Ideal & 183.4 / 18.7 & 163.9 / 30.8 & 163.9 / 30.8 & 171.7 / 31.7 \\
Constant deviation & 569.0 / 27.6 & 471.5 / 40.2 & 471.4 / 40.2 & 522.9 / 37.3 \\
Linear drift & 437.5 / 28.1 & 368.1 / 42.4 & 369.1 / 42.2 & 393.8 / 41.6 \\
Convex drift & 466.0 / 25.5 & 398.5 / 39.5 & 399.4 / 39.3 & 424.3 / 39.3 \\
Concave drift & 422.3 / 27.4 & 354.8 / 42.0 & 355.8 / 41.8 & 383.7 / 40.7 \\
Periodic pulses I & 891.1 / 25.1 & 836.0 / 30.3 & 795.2 / 35.1 & 862.0 / 24.3 \\
Random-period pulses & 513.5 / 25.3 & 479.6 / 30.9 & 455.4 / 35.8 & 490.3 / 26.6 \\
Periodic pulses II & 3569.5 / 25.3 & 3229.7 / 34.5 & 3134.1 / 37.1 & 3362.0 / 31.3 \\
\hline
\end{tabular}
\end{table*}

\begin{table*}[!b]
\centering
\footnotesize
\renewcommand{\arraystretch}{1.1}
\caption{Total accepted output and fraction of flagged windows for the over-extraction-capped configurations on the second-order Markov data with $\eta<0$. Each entry gives the total accepted output (Mbits) / the fraction of flagged windows (\%).}
\label{tab:B-2}
\begin{tabular}{lcccc}
\hline
Type & CX & CX+ADWIN & CX+PH & Proposed \\
\hline
Ideal & 183.4 / 18.7 & 161.4 / 37.5 & 163.1 / 35.0 & 166.4 / 34.5 \\
Constant deviation & 569.0 / 27.6 & 391.2 / 53.7 & 443.6 / 44.3 & 474.0 / 43.9 \\
Linear drift & 437.5 / 28.1 & 305.5 / 56.5 & 342.3 / 41.4 & 362.4 / 46.9 \\
Convex drift & 466.0 / 25.5 & 342.9 / 52.7 & 379.8 / 38.1 & 395.2 / 44.2 \\
Concave drift & 422.3 / 27.4 & 297.3 / 56.0 & 336.4 / 40.4 & 352.2 / 46.4 \\
Periodic pulses I & 891.1 / 25.1 & 787.6 / 28.1 & 807.9 / 28.3 & 809.8 / 28.8 \\
Random-period pulses & 513.5 / 25.3 & 449.4 / 28.7 & 464.5 / 28.8 & 458.8 / 31.3 \\
Periodic pulses II & 3569.5 / 25.3 & 2934.0 / 34.2 & 3141.1 / 31.4 & 3147.2 / 35.9 \\
\hline
\end{tabular}
\end{table*}

\begin{table*}[!t]
\centering
\footnotesize
\renewcommand{\arraystretch}{1.1}
\caption{Total accepted output and fraction of flagged windows for the dominance-selected configurations on the second-order Markov data with $\eta>0$. Each entry gives the total accepted output (Mbits) / the fraction of flagged windows (\%).}
\label{tab:B-3}
\begin{tabular}{lcccc}
\hline
Type & CX & CX+ADWIN & CX+PH & Proposed \\
\hline
Ideal & 178.9 / 21.3 & 160.0 / 32.9 & 160.0 / 32.9 & 167.7 / 33.8 \\
Constant deviation & 554.5 / 34.2 & 454.3 / 48.3 & 454.3 / 48.3 & 475.3 / 49.1 \\
Linear drift & 304.6 / 31.4 & 253.5 / 45.4 & 253.9 / 45.3 & 263.0 / 46.5 \\
Convex drift & 320.8 / 27.9 & 274.7 / 41.1 & 274.9 / 41.0 & 285.1 / 42.4 \\
Concave drift & 302.8 / 30.8 & 252.4 / 44.9 & 252.7 / 44.8 & 263.0 / 45.9 \\
Periodic pulses I & 139.9 / 26.6 & 131.0 / 32.1 & 122.1 / 38.3 & 124.5 / 36.3 \\
Random-period pulses & 140.0 / 26.6 & 130.5 / 32.5 & 123.0 / 37.7 & 125.2 / 35.6 \\
Periodic pulses II & 3305.9 / 26.2 & 3007.8 / 34.6 & 2916.7 / 37.3 & 3012.7 / 33.1 \\
\hline
\end{tabular}
\end{table*}

\begin{table*}[!t]
\centering
\footnotesize
\renewcommand{\arraystretch}{1.1}
\caption{Total accepted output and fraction of flagged windows for the over-extraction-capped configurations on the second-order Markov data with $\eta>0$. Each entry gives the total accepted output (Mbits) / the fraction of flagged windows (\%).}
\label{tab:B-4}
\begin{tabular}{lcccc}
\hline
Type & CX & CX+ADWIN & CX+PH & Proposed \\
\hline
Ideal & 178.9 / 21.3 & 156.3 / 39.7 & 156.3 / 37.6 & 162.6 / 36.4 \\
Constant deviation & 554.5 / 34.2 & 356.1 / 62.9 & 373.8 / 52.0 & 424.4 / 54.9 \\
Linear drift & 304.6 / 31.4 & 204.5 / 59.6 & 214.8 / 47.2 & 239.6 / 51.7 \\
Convex drift & 320.8 / 27.9 & 233.7 / 54.1 & 242.2 / 44.6 & 264.9 / 47.0 \\
Concave drift & 302.8 / 30.8 & 207.2 / 58.6 & 218.5 / 45.9 & 240.9 / 50.9 \\
Periodic pulses I & 139.9 / 26.6 & 123.6 / 29.5 & 123.3 / 29.6 & 115.2 / 40.9 \\
Random-period pulses & 140.0 / 26.6 & 120.9 / 30.3 & 120.8 / 30.4 & 115.7 / 40.3 \\
Periodic pulses II & 3305.9 / 26.2 & 2707.9 / 34.2 & 2767.6 / 32.3 & 2805.1 / 37.6 \\
\hline
\end{tabular}
\end{table*}

\begin{table*}[!b]
\centering
\footnotesize
\renewcommand{\arraystretch}{1.1}
\caption{Results after the second-order correction for the dominance-selected configurations on the test data. Each entry gives the total accepted output (Mbits) / the fraction of flagged windows (\%).}
\label{tab:C-1}
\begin{tabular}{lcccc}
\hline
Type & CX & CX+ADWIN & CX+PH & Proposed \\
\hline
Ideal & 37.8 / 0 & 39.5 / 0 & 39.5 / 0 & 41.9 / 0 \\
Constant deviation & 143.0 / 0.029 & 149.4 / 0.020 & 149.4 / 0.020 & 160.3 / 0 \\
Linear drift & 102.5 / 0.011 & 107.4 / 0.008 & 107.3 / 0.008 & 114.2 / 0 \\
Convex drift & 105.3 / 0.007 & 110.2 / 0.010 & 110.2 / 0.010 & 117.2 / 0.011 \\
Concave drift & 98.4 / 0.017 & 103.0 / 0.015 & 103.0 / 0.015 & 109.8 / 0.005 \\
Periodic pulses I & 201.7 / 0.014 & 205.5 / 0.013 & 208.8 / 0.015 & 216.3 / 0.006 \\
Random-period pulses & 116.3 / 0.043 & 118.6 / 0.049 & 120.5 / 0.085 & 125.6 / 0.088 \\
Periodic pulses II & 786.8 / 0.023 & 813.8 / 0.020 & 820.3 / 0.017 & 865.6 / 0.011 \\
\hline
\end{tabular}
\end{table*}

This study proposes a window-switching method and an output-length correction term to adjust the window sizes and output length of a QRNG in response to changes in its entropy source.
For the next extraction, the window-switching method selects the large window when differences among blockwise min-entropy estimates are small relative to estimation error and the small window when those differences are large.
Using the large window reduces the margin subtracted per raw bit and thus increases the output length.
When differences among blockwise estimates are large relative to estimation error, the output-length correction term reduces the output length of the current extraction window to suppress over-extraction.
When the differences are small, it increases the output length to limit reductions in the total number of output bits.

To evaluate the proposed method, we used simulated data representing sources with either constant or time-varying statistical properties.
We calculated the true min-entropy and compared the methods in terms of the total accepted output and the fraction of flagged windows.
We evaluated the proposed method on data not used for parameter selection, using three baseline methods: CX, which keeps the window sizes fixed, and CX+ADWIN and CX+PH, which switch windows in response to alarms from ADWIN and the Page–Hinkley test, respectively.
With the dominance-selected configurations, the proposed method’s total accepted output exceeded that of all three baseline methods for every type in the test data and the unseen-condition data, with gains over CX of 7.2\% to 12.1\% and 8.0\% to 19.0\%, respectively.
In most comparisons, the proposed method’s fraction of flagged windows was no higher than that of the corresponding baseline, but it was higher for some types.
On the test data, the percentage change in the total accepted output after applying the output-length correction term ranged from −1.1\% to +0.5\% across types.
The total number of flagged windows decreased from 282 to 130 on the test data and from 282 to 156 on the unseen-condition data.

By contrast, the gain in the total accepted output did not persist on data that violated the estimator’s assumptions, and the method had limited ability to suppress over-extraction on data with random change points.
This study also does not provide a theoretical guarantee on the probability that the output length exceeds the allowed output length.
Deriving a theoretical upper bound on this probability and extending the proposed method to account for a wider range of dependence structures in the source remain tasks for future work.

\appendices

\section{Candidate Parameter Values}
\label{app:A}

Table~\ref{tab:A-1} lists the candidate parameter values for each method.
We compare 13 configurations for the proposed method’s output-length correction term $g$.
One configuration uses $\alpha=0$, and the remaining 12 cover all combinations of the four positive candidate values of $\alpha$ and the three candidate values of $q_g$.
Under each selection criterion, we evaluate 163,800 candidate configurations for the proposed method, 13,200 for CX+ADWIN, and 25,200 for CX+PH.

\section{Output and Over-Extraction by Type in Second-Order Markov Data}
\label{app:B}

For each type of second-order Markov data, Tables~\ref{tab:B-1} to~\ref{tab:B-4} show the total accepted output and the fraction of flagged windows for all four methods.
The results are grouped by the sign of the dependence coefficient and the selection criterion.
For $\eta>0$, we exclude from the evaluation any generation condition for which the second-order model’s min-entropy per bit cannot be reduced below that of the first-order model.
Because the sets of conditions evaluated for the two signs of the dependence coefficient differ, we compare the total accepted output across methods separately for each sign.

In a post hoc analysis, we apply a second-order correction based on a second-order Markov model to all four methods and report the results in Appendix~\ref{app:C}.

\section{Results of Applying the Second-Order Correction to the Output Length}
\label{app:C}

When the current bit also depends on the bit two positions earlier, the first-order Markov estimator can overestimate the min-entropy per bit.
To reduce the risk of over-extraction due to this overestimation, we apply the second-order correction post hoc.

We calculate the correction per raw bit using up to 256 of the most recent passed blocks preceding the current extraction window.
Within each block, we count the occurrences of each pattern of three consecutive bits.
We use these counts to estimate the min-entropy per bit separately for the first-order and second-order Markov models.
All four methods retain their existing configurations and window-switching rules.
The output-length formula includes an additional deduction per raw bit (first-order estimate − second-order estimate) only when the second-order estimate is lower than the first-order estimate.
We skip the current extraction window if fewer than 32 passed blocks precede it or if either estimate is unavailable.

For a given window, the output length decreases or remains unchanged after the second-order correction.
However, if a window flagged for over-extraction before correction is accepted after correction, its corrected output length contributes to the total accepted output, so this total can increase.
Tables~\ref{tab:3-1} to~\ref{tab:3-4} in the main text and Tables~\ref{tab:B-1} to~\ref{tab:B-4} in Appendix~\ref{app:B} give the results before the second-order correction, while Tables~\ref{tab:C-1} to~\ref{tab:C-8} give the results after correction.

For every type of second-order Markov data in Tables~\ref{tab:C-5} to~\ref{tab:C-8}, all four methods had a lower fraction of flagged windows after correction than before, under both signs of the dependence coefficient and both selection criteria.
Across these results, the maximum fraction of flagged windows after correction was 0.185\%.

\begin{table*}[!tp]
\centering
\footnotesize
\renewcommand{\arraystretch}{1.1}
\caption{Results after the second-order correction for the dominance-selected configurations on the unseen-condition data. Each entry gives the total accepted output (Mbits) / the fraction of flagged windows (\%).}
\label{tab:C-2}
\begin{tabular}{lcccc}
\hline
Type & CX & CX+ADWIN & CX+PH & Proposed \\
\hline
Constant deviation & 68.1 / 0.008 & 72.2 / 0 & 72.2 / 0 & 81.1 / 0 \\
Linear drift & 84.0 / 0.021 & 88.1 / 0.019 & 87.9 / 0.019 & 94.7 / 0.005 \\
Convex drift & 98.2 / 0.010 & 102.9 / 0.011 & 102.8 / 0.010 & 109.8 / 0.005 \\
Concave drift & 93.5 / 0.018 & 98.0 / 0.015 & 97.9 / 0.017 & 104.6 / 0.011 \\
Periodic pulses I & 209.9 / 0.009 & 213.9 / 0.009 & 217.9 / 0.007 & 228.7 / 0.004 \\
Random-period pulses & 122.0 / 0.024 & 124.3 / 0.033 & 126.4 / 0.055 & 132.0 / 0.075 \\
Periodic pulses II & 774.1 / 0.013 & 795.4 / 0.013 & 803.5 / 0.013 & 843.9 / 0.012 \\
\hline
\end{tabular}
\end{table*}

\begin{table*}[!tp]
\centering
\footnotesize
\renewcommand{\arraystretch}{1.1}
\caption{Results after the second-order correction for the over-extraction-capped configurations on the test data. Each entry gives the total accepted output (Mbits) / the fraction of flagged windows (\%).}
\label{tab:C-3}
\begin{tabular}{lcccc}
\hline
Type & CX & CX+ADWIN & CX+PH & Proposed \\
\hline
Ideal & 37.8 / 0 & 43.0 / 0 & 42.8 / 0 & 42.3 / 0 \\
Constant deviation & 143.0 / 0.029 & 165.3 / 0.030 & 161.6 / 0.035 & 162.3 / 0.137 \\
Linear drift & 102.5 / 0.011 & 117.7 / 0.006 & 114.4 / 0.020 & 115.5 / 0.016 \\
Convex drift & 105.3 / 0.007 & 120.6 / 0.022 & 117.5 / 0.031 & 118.4 / 0.016 \\
Concave drift & 98.4 / 0.017 & 113.2 / 0.011 & 109.8 / 0.017 & 111.0 / 0.038 \\
Periodic pulses I & 201.7 / 0.014 & 213.3 / 0.021 & 214.5 / 0.022 & 219.3 / 0.017 \\
Random-period pulses & 116.3 / 0.043 & 122.7 / 0.070 & 123.5 / 0.126 & 127.3 / 0.112 \\
Periodic pulses II & 786.8 / 0.023 & 871.6 / 0.024 & 843.8 / 0.026 & 876.0 / 0.037 \\
\hline
\end{tabular}
\end{table*}

\begin{table*}[!tp]
\centering
\footnotesize
\renewcommand{\arraystretch}{1.1}
\caption{Results after the second-order correction for the over-extraction-capped configurations on the unseen-condition data. Each entry gives the total accepted output (Mbits) / the fraction of flagged windows (\%).}
\label{tab:C-4}
\begin{tabular}{lcccc}
\hline
Type & CX & CX+ADWIN & CX+PH & Proposed \\
\hline
Constant deviation & 68.1 / 0.008 & 84.3 / 0 & 83.8 / 0.004 & 82.8 / 0.016 \\
Linear drift & 84.0 / 0.021 & 97.8 / 0.022 & 95.2 / 0.014 & 95.9 / 0.041 \\
Convex drift & 98.2 / 0.010 & 113.1 / 0 & 109.7 / 0.010 & 111.1 / 0.027 \\
Concave drift & 93.5 / 0.018 & 108.0 / 0.017 & 104.2 / 0.013 & 105.8 / 0.047 \\
Periodic pulses I & 209.9 / 0.009 & 220.9 / 0.010 & 223.1 / 0.012 & 231.7 / 0.010 \\
Random-period pulses & 122.0 / 0.024 & 128.7 / 0.049 & 129.1 / 0.111 & 133.6 / 0.094 \\
Periodic pulses II & 774.1 / 0.013 & 841.2 / 0.017 & 829.5 / 0.019 & 854.4 / 0.028 \\
\hline
\end{tabular}
\end{table*}

\begin{table*}[!tp]
\centering
\footnotesize
\renewcommand{\arraystretch}{1.1}
\caption{Results after the second-order correction for the dominance-selected configurations on the second-order Markov data with $\eta<0$. Each entry gives the total accepted output (Mbits) / the fraction of flagged windows (\%).}
\label{tab:C-5}
\begin{tabular}{lcccc}
\hline
Type & CX & CX+ADWIN & CX+PH & Proposed \\
\hline
Ideal & 196.7 / 0 & 206.9 / 0 & 206.9 / 0 & 221.5 / 0 \\
Constant deviation & 748.0 / 0.046 & 786.5 / 0.039 & 786.5 / 0.039 & 843.4 / 0.011 \\
Linear drift & 536.3 / 0.031 & 564.7 / 0.026 & 564.3 / 0.027 & 602.7 / 0.011 \\
Convex drift & 548.7 / 0.019 & 578.5 / 0.019 & 578.1 / 0.019 & 617.7 / 0.010 \\
Concave drift & 514.1 / 0.033 & 542.0 / 0.039 & 541.7 / 0.038 & 578.7 / 0.012 \\
Periodic pulses I & 1034.2 / 0.077 & 1058.3 / 0.080 & 1077.0 / 0.094 & 1110.8 / 0.054 \\
Random-period pulses & 597.3 / 0.099 & 611.9 / 0.108 & 622.6 / 0.154 & 645.7 / 0.118 \\
Periodic pulses II & 4168.9 / 0.050 & 4324.6 / 0.049 & 4366.9 / 0.050 & 4605.1 / 0.029 \\
\hline
\end{tabular}
\end{table*}

\begin{table*}[!tp]
\centering
\footnotesize
\renewcommand{\arraystretch}{1.1}
\caption{Results after the second-order correction for the over-extraction-capped configurations on the second-order Markov data with $\eta<0$. Each entry gives the total accepted output (Mbits) / the fraction of flagged windows (\%).}
\label{tab:C-6}
\begin{tabular}{lcccc}
\hline
Type & CX & CX+ADWIN & CX+PH & Proposed \\
\hline
Ideal & 196.7 / 0 & 227.8 / 0 & 225.9 / 0 & 224.0 / 0 \\
Constant deviation & 748.0 / 0.046 & 882.2 / 0.041 & 850.6 / 0.064 & 855.7 / 0.080 \\
Linear drift & 536.3 / 0.031 & 625.9 / 0.020 & 601.6 / 0.042 & 610.3 / 0.041 \\
Convex drift & 548.7 / 0.019 & 640.7 / 0.017 & 615.2 / 0.022 & 625.3 / 0.030 \\
Concave drift & 514.1 / 0.033 & 602.9 / 0.038 & 577.1 / 0.038 & 586.2 / 0.056 \\
Periodic pulses I & 1034.2 / 0.077 & 1105.6 / 0.106 & 1095.3 / 0.102 & 1127.9 / 0.104 \\
Random-period pulses & 597.3 / 0.099 & 640.6 / 0.137 & 633.2 / 0.147 & 655.2 / 0.185 \\
Periodic pulses II & 4168.9 / 0.050 & 4657.8 / 0.054 & 4518.6 / 0.065 & 4666.8 / 0.070 \\
\hline
\end{tabular}
\end{table*}

\begin{table*}[!tp]
\centering
\footnotesize
\renewcommand{\arraystretch}{1.1}
\caption{Results after the second-order correction for the dominance-selected configurations on the second-order Markov data with $\eta>0$. Each entry gives the total accepted output (Mbits) / the fraction of flagged windows (\%).}
\label{tab:C-7}
\begin{tabular}{lcccc}
\hline
Type & CX & CX+ADWIN & CX+PH & Proposed \\
\hline
Ideal & 199.1 / 0 & 209.4 / 0 & 209.4 / 0 & 224.2 / 0 \\
Constant deviation & 741.2 / 0.006 & 776.8 / 0.002 & 776.8 / 0.002 & 833.4 / 0.001 \\
Linear drift & 389.9 / 0.001 & 409.3 / 0.001 & 409.2 / 0.001 & 438.0 / 0.001 \\
Convex drift & 390.1 / 0 & 410.3 / 0 & 410.2 / 0 & 439.3 / 0 \\
Concave drift & 384.5 / 0.004 & 404.1 / 0.001 & 404.0 / 0.001 & 432.6 / 0 \\
Periodic pulses I & 168.6 / 0.013 & 172.5 / 0.015 & 176.5 / 0.019 & 190.2 / 0.032 \\
Random-period pulses & 168.1 / 0.022 & 172.2 / 0.033 & 175.5 / 0.045 & 188.9 / 0.075 \\
Periodic pulses II & 3932.9 / 0.011 & 4073.8 / 0.014 & 4115.1 / 0.018 & 4394.1 / 0.041 \\
\hline
\end{tabular}
\end{table*}

\begin{table*}[!tp]
\centering
\footnotesize
\renewcommand{\arraystretch}{1.1}
\caption{Results after the second-order correction for the over-extraction-capped configurations on the second-order Markov data with $\eta>0$. Each entry gives the total accepted output (Mbits) / the fraction of flagged windows (\%).}
\label{tab:C-8}
\begin{tabular}{lcccc}
\hline
Type & CX & CX+ADWIN & CX+PH & Proposed \\
\hline
Ideal & 199.1 / 0 & 230.4 / 0 & 229.6 / 0 & 226.8 / 0 \\
Constant deviation & 741.2 / 0.006 & 856.6 / 0.001 & 845.8 / 0.005 & 843.6 / 0.007 \\
Linear drift & 389.9 / 0.001 & 450.5 / 0 & 443.2 / 0.001 & 443.1 / 0.004 \\
Convex drift & 390.1 / 0 & 452.0 / 0 & 445.6 / 0 & 444.4 / 0 \\
Concave drift & 384.5 / 0.004 & 445.3 / 0.001 & 437.5 / 0.003 & 437.7 / 0.003 \\
Periodic pulses I & 168.6 / 0.013 & 178.8 / 0.027 & 179.2 / 0.030 & 192.7 / 0.096 \\
Random-period pulses & 168.1 / 0.022 & 180.2 / 0.043 & 180.4 / 0.076 & 191.3 / 0.128 \\
Periodic pulses II & 3932.9 / 0.011 & 4371.8 / 0.029 & 4324.4 / 0.054 & 4450.0 / 0.092 \\
\hline
\end{tabular}
\end{table*}

\FloatBarrier

\section*{Acknowledgements}
This work was supported by NORMA, Inc.

\end{document}